\documentclass[11pt,a4paper]{article}
\usepackage[margin=25mm]{geometry}
\usepackage{amsmath,amssymb,amsthm,booktabs}
\usepackage{graphicx}
\usepackage{authblk}
\usepackage[hidelinks]{hyperref}
\newtheorem{theorem}{Theorem}
\newtheorem{lemma}[theorem]{Lemma}
\newtheorem*{restatedconstanttheorem}{Theorem~\ref{thm:constant}}
\newcommand{\kett}[1]{\lvert #1\rangle}
\newcommand{\pref}{\mathcal{T}}
\hypersetup{pdftitle={A linear-size, logarithmic-depth quantum constant adder with one dirty ancilla}}
\title{\bfseries A linear-size, logarithmic-depth quantum constant adder with one dirty ancilla}
\author{Jingquan Luo\thanks{luojq25@mail2.sysu.edu.cn} }
\author{Lvzhou Li\thanks{Corresponding author: lilvzh@mail.sysu.edu.cn}}
\affil{Institute of Quantum Computing  and Software, School of Computer Science and Engineering, Sun Yat-sen University, Guangzhou 510006, China}
\date{}
 
\begin{document}
\maketitle
\begin{abstract}
Quantum arithmetic circuits often add known classical constants, for instance when implementing modular arithmetic for Shor's factoring algorithm. We give an exact circuit that performs this addition modulo \(2^n\) on an \(n\)-qubit register. It uses one dirty ancilla and \(O(n)\) NOT, CNOT, and Toffoli gates. With all-to-all connectivity, its depth is \(O(\log(n+1))\). The gate count, depth, and number of ancillas are optimal in the worst case over constants.
\end{abstract}

\section{Introduction}\label{sec:intro}

Reversible arithmetic is a building block of many quantum algorithms. In Shor's factoring algorithm, order finding uses modular exponentiation, which can be implemented through controlled modular multiplications. These multiplications in turn use repeated additions of known offsets~\cite{shor,vedral,haner,gidney-ekera}. Reducing the cost of arithmetic circuits can therefore reduce the cost of the algorithms that call them.

There are two forms of in-place addition, distinguished by how the addend is supplied. A \emph{quantum--quantum adder} acts on two \(n\)-qubit input registers and preserves the first. A \emph{classical--quantum adder}, also called a constant adder, acts on one \(n\)-qubit input register and takes a classical parameter \(c\) known at circuit synthesis time. Their actions on computational-basis states are
\begin{align}
  \operatorname{ADD}_n\kett{a}\kett{x}
    &=\kett{a}\kett{(x+a)\bmod 2^n},
    \label{eq:quantum-addition}\\
  U_c\kett{x}
    &=\kett{(x+c)\bmod 2^n}.
    \label{eq:constant-addition}
\end{align}
Here \(a,x,c\in\{0,\ldots,2^n-1\}\), and the maps extend linearly to superpositions.

For quantum--quantum addition, Vedral, Barenco, and Ekert gave early reversible networks for addition and modular exponentiation~\cite{vedral}. In the ripple-carry approach, each position passes its carry to the next position. Cuccaro et al.\ obtained linear size and depth with one clean ancilla~\cite{cuccaro}. Takahashi and Kunihiro eliminated the ancilla while retaining linear size and depth, and Takahashi, Tani, and Kunihiro subsequently reduced the gate count~\cite{takahashi-kunihiro,takahashi-tani-kunihiro}. In the Fourier approach, Draper replaced carry propagation with controlled phase rotations and obtained addition without an ancillary register~\cite{draper-qft}.

Carry-lookahead circuits compute carries in parallel. Draper, Kutin, Rains, and Svore achieved \(O(n)\) gates and \(O(\log n)\) depth with \(O(n)\) ancillas~\cite{qcla}. Takahashi, Tani, and Kunihiro reduced the workspace to \(O(n/\log n)\) while retaining those size and depth bounds~\cite{takahashi-tani-kunihiro}. A separate line of work optimizes the cost of fault-tolerant gate decompositions. Gidney used measurement-based uncomputation of temporary logical ANDs to reduce the \(T\)-count of ripple-carry addition~\cite{gidney-halving}.

For low depth with no ancillas, Remaud and Vandaele parallelized the CNOT and Toffoli ladders of a ripple-carry adder, obtaining \(O(n\log n)\) gates and \(O(\log^2 n)\) depth~\cite{remaud}. Nie et al.\ subsequently obtained an exact ancilla-free adder with \(O(n)\) gates and \(O(\log n)\) depth over NOT, CNOT, and Toffoli gates~\cite{nie}.

For classical--quantum addition, the standard exact Fourier-based circuit uses \(O(n^2)\) gates, \(O(n)\) depth, and no ancillas, counting controlled phase rotations as elementary gates~\cite{draper-qft}.
Among classical reversible constructions, the constant adder of H\"aner, Roetteler, and Svore uses \(O(n\log n)\) gates, \(O(n)\) depth, and one dirty ancilla~\cite{haner}. Remaud and Vandaele report \(O(n\log^2 n)\) gates, \(O(\log^3 n)\) depth, and one dirty ancilla~\cite{remaud}. Vandaele's constant adder uses \(O(n\log n)\) gates, \(O(\log^2 n)\) depth, and one dirty ancilla~\cite{vandaele}.

In a model with mid-circuit measurement, Gidney's constant adder uses \(O(n)\) gates and \(O(n)\) depth with three clean ancillas. A variant has the same asymptotic gate count and depth with two clean and \(n-2\) dirty ancillas~\cite{gidney}.

\begin{table}[htbp]
  \centering
  \small
  \begin{tabular}{@{}lccc@{}}
    \toprule
    Constant adder & Gate count & Depth & Auxiliary qubits \\
    \midrule
    H\"aner et al.~\cite{haner}
      & \(O(n\log n)\) & \(O(n)\) & 1 dirty \\
    Remaud and Vandaele~\cite{remaud}
      & \(O(n\log^2 n)\) & \(O(\log^3 n)\) & 1 dirty \\
    Gidney~\cite{gidney}
      & \(O(n)\) & \(O(n)\) & 3 clean \\
    Vandaele~\cite{vandaele}
      & \(O(n\log n)\) & \(O(\log^2 n)\) & 1 dirty \\
    Theorem~\ref{thm:constant}
      & \(O(n)\) & \(O(\log n)\) & 1 dirty \\
    \bottomrule
  \end{tabular}
  \caption{Resource bounds for in-place constant addition. Gidney's circuit also uses measurements and classical feedforward.}
  \label{tab:constant-adders}
\end{table}

Table~\ref{tab:constant-adders} motivates the question of whether an exact constant adder can achieve linear gate count and logarithmic depth with one dirty ancilla for every \(n\)-bit constant. We consider classical reversible circuits over the NCT gate set \(\{X,\mathrm{CNOT},\mathrm{Toffoli}\}\), with \(X\) denoting NOT. We assume all-to-all connectivity and count every NCT gate toward the total size. Gates in a depth layer act on disjoint wires. A dirty ancilla can begin in an arbitrary state and must be returned with its correlations intact.

\begin{theorem}[Constant addition]\label{thm:constant}
For every \(n\ge 1\) and \(c\in\{0,\ldots,2^n-1\}\), there is an exact NCT circuit for \(U_c\otimes I\) on \(n+1\) qubits with all-to-all connectivity. It uses \(O(n)\) gates and has depth \(O(\log(n+1))\). The identity acts on the single dirty ancilla.
\end{theorem}

All three bounds are tight in the worst case over \(c\). For \(c=1\), the most significant output bit \(x_{n-1}\oplus\prod_{i=0}^{n-2}x_i\) depends on every input bit. Since each NCT gate acts on at most three wires, a layer can at most triple the number of wires in the backward light cone of that output. Tracing the same cone backward gate by gate adds at most two wires per gate. A circuit with depth \(D\) and \(G\) gates therefore satisfies \(3^D\ge n\) and \(1+2G\ge n\), giving \(\Omega(\log n)\) depth and \(\Omega(n)\) gates.

Increment is a single cycle on the \(2^n\) basis states and hence an odd permutation. On \(n\ge4\) wires, an NCT gate supported on \(k\le3\) wires induces \(2^{n-k}\) copies of its local permutation. The number of copies is even, so every such gate and every composition of them induces an even permutation~\cite[Lemma~11]{shende}. An NCT circuit for increment therefore needs an additional qubit when \(n\ge4\).

\paragraph{Proof technique.}
We write the sum in two passes, first at positions where the constant has a zero and then at positions where it has a one.
In each pass, we list the positions being updated from least to most significant.
Two successive positions in this list belong to the same segment if the bits between them pass the carry through unchanged.
If the intervening bits force a fixed carry, the next position begins a new segment.

In the first pass, the gaps still hold the original input bits, and the constant has a one at each of these positions.
An input one in a gap sets the carry to one, and an input zero passes the carry through unchanged.
Thus a gap containing any input one starts the next segment with carry one.
Within each segment, all the selected constant bits are zero, so adding the incoming carry of one increments the segment.
The lowest segment is incremented exactly when there is an input one below it.

In the second pass, the gaps hold the sum bits written by the first pass.
At these positions the constant is zero, so the sum bit is the XOR of the original input bit and the incoming carry, and the outgoing carry is their product.
A sum bit of one means the two bits differ, so the outgoing carry is zero.
A sum bit of zero means they agree, so the outgoing carry equals the incoming carry.
A gap containing any sum bit of one therefore starts the next segment with carry zero.
The lowest segment also starts with carry zero because all lower constant bits are zero.
On a segment of \(t\) selected positions, the constant contributes \(2^t-1\) because all \(t\) constant bits are one.
With zero incoming carry, this is equivalent to subtracting one modulo \(2^t\).

We obtain these updates by adding or subtracting a borrowed addend and its bitwise complement within each segment.
To let the intervening bits jointly control carry propagation, we extend the Toffoli ladder used by Nie et al.~\cite[Eq.~(5)]{nie} so that each step can depend on several control bits being one.
The construction in Lemma~\ref{lem:product-ladder} can be used independently of the adder and has linear size and logarithmic depth in the total number of data and control bits.

Finally, we follow H\"aner et al.~\cite[Fig.~5]{haner} in splitting the register into two halves and correcting for the carry from the lower half.
Each addition needs at most as many borrowed qubits as the width of the half it updates, so the other half and one extra dirty ancilla provide enough workspace.

Section~\ref{sec:prelim} introduces the circuit primitives and extends the controlled ladder to product controls. Section~\ref{sec:space} derives the two passes, gives a circuit for segmented addition, and finally obtains a constant adder with one dirty ancilla.

\section{Preliminaries}\label{sec:prelim}

\subsection{Circuit model and elementary operations}\label{sec:primitives}

We number bits from 0, starting with the least significant bit. An \(m\)-bit string \(x=(x_0,\ldots,x_{m-1})\) represents the integer \(\sum_{i=0}^{m-1}2^i x_i\). Addition is taken modulo \(2^m\) unless a carry-out bit is explicitly retained. We write \(\oplus\) for XOR, use juxtaposition for the AND of bits, and write \([P]\) for the bit indicating whether a predicate \(P\) holds.

We use the all-to-all NCT model of Section~\ref{sec:intro}. Size is the total number of elementary gates, and gates in the same depth layer act on disjoint wires. A clean ancilla starts and ends in \(\kett{0}\). A dirty ancilla may start in an arbitrary state. If a circuit implements \(U\) on the data and borrows a register \(D\), its joint action must be \(U\otimes I_D\), including when \(D\) is entangled with the data or a reference system.

The following lemmas give the primitive circuits used in the construction. In each lemma, \(m\) is the register width or the number of controls, as appropriate.

\begin{lemma}[Fanout {\cite[Lemma~2]{vandaele}}]\label{lem:fanout}
For \(m\ge1\), fanout from a control bit \(b\) to \(m\) target bits uses \(O(m)\) CNOT gates, has depth \(O(\log(m+1))\), and needs no ancillas. It maps
\[
  (b,x_0,\ldots,x_{m-1})\mapsto
  (b,x_0\oplus b,\ldots,x_{m-1}\oplus b).
\]
The targets may have arbitrary initial values.
\end{lemma}

\begin{lemma}[Multi-controlled NOT {\cite[Corollary~3]{nie-toffoli}}]\label{lem:multi-controlled-not}
For \(m\ge1\), the map \((u,t)\mapsto(u,t\oplus \prod_{i=0}^{m-1}u_i)\)
can be implemented with \(O(m)\) NCT gates, depth \(O(\log(m+1))\), and at most one dirty ancilla. With no controls, it is \(X\) on \(t\).
\end{lemma}

Taking \(U=X\) in the cited construction leaves only NOTs and bounded-arity controlled NOTs as elementary building blocks. Each building block with more than two controls can be expanded into a constant-size NCT circuit by borrowing an idle wire within its recursive block.

\begin{lemma}[Comparison to a constant {\cite[Theorem~3]{vandaele}}]\label{lem:constant-comparator}
For an \(m\)-bit input \(x\), \(m\ge1\), and a fixed threshold \(0\le\tau\le2^m\), the map
\((x,t)\mapsto(x,t\oplus[x\ge\tau])\)
can be implemented with \(O(m)\) NCT gates, depth \(O(\log(m+1))\), and at most one dirty ancilla.
\end{lemma}

For \(1\le\tau<2^m\), use the strict comparison \(x>\tau-1\). The thresholds \(\tau=0\) and \(\tau=2^m\) give \(X\) on \(t\) and the identity, respectively.

\begin{lemma}[Controlled increment and decrement {\cite[Corollary~7]{vandaele}}]\label{lem:controlled-increment}
Let \(b\in\{0,1\}\) be a single control bit and let \(x\) be an \(m\)-bit register, with \(m\ge1\). Each map
\((b,x)\mapsto(b,(x\pm b)\bmod 2^m)\)
can be implemented with \(O(m)\) NCT gates, depth \(O(\log(m+1))\), and at most one dirty ancilla.
\end{lemma}

Reversing the controlled increment circuit gives controlled decrement.

\subsection{Controlled ladders}\label{sec:controlled-ladder}

\begin{figure}[htbp]
  \centering
  \includegraphics{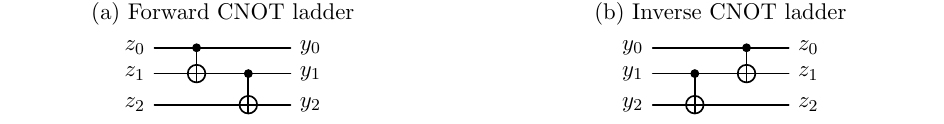}
  \caption{The CNOT ladder and its inverse on three data bits. The forward circuit computes \(y_0=z_0\), \(y_1=z_1\oplus z_0\), and \(y_2=z_2\oplus y_1\). The inverse reverses the gate order to recover \(z\) from \(y\).}
  \label{fig:cnot-ladder}
\end{figure}

Let \(z=(z_0,\ldots,z_{s-1})\) be an \(s\)-bit data register, with \(s\ge1\). The forward CNOT ladder applies a CNOT from wire \(j\) to wire \(j+1\) for \(j=0,\ldots,s-2\), in that order. It computes the XOR prefixes, so wire \(j\) ends with \(\bigoplus_{i=0}^{j}z_i\). The inverse applies the same gates in reverse order. For \(s=1\), both circuits are the identity. Figure~\ref{fig:cnot-ladder} shows the two circuits on three data wires.

\begin{lemma}[CNOT ladders {\cite[Section~3]{remaud}}]\label{lem:cnot-ladder}
The forward and inverse CNOT ladders on \(s\) data wires admit circuits with \(O(s)\) CNOT gates, \(O(\log(s+1))\) depth, and no ancillas.
\end{lemma}

\begin{figure}[htbp]
  \centering
  \includegraphics{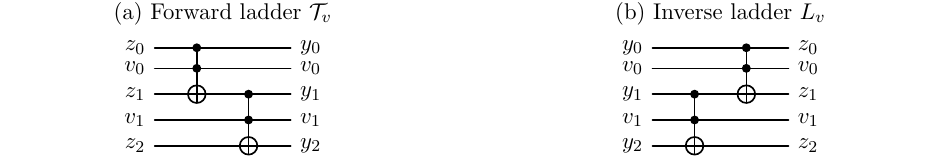}
  \caption{The Toffoli ladder and its inverse on three data bits. The forward circuit updates the middle bit to \(y_1=z_1\oplus v_0z_0\) before using it to update the last bit. The inverse uses \(y_1\) to restore the last bit before restoring the middle bit. Both circuits preserve \(v_0\) and \(v_1\).}
  \label{fig:controlled-ladder-targets}
\end{figure}

A Toffoli ladder adds a distinct control bit to each gate of the CNOT ladder. Let \(v=(v_0,\ldots,v_{s-2})\) be the separate control register. For \(0\le j<s-1\), the Toffoli gate \(G_j\) targets data wire \(j+1\), with data wire \(j\) and control wire \(v_j\) as its two controls. The forward ladder \(\pref_v\) applies the \(G_j\) in increasing order of \(j\), and its inverse \(L_v=\pref_v^{-1}\) applies them in reverse order. Both preserve \(v\). When every \(v_j=1\), their action on the data reduces to the corresponding CNOT ladder. Figure~\ref{fig:controlled-ladder-targets} shows the two Toffoli circuits.

In the forward ladder, \(G_j\) reads the updated bit on wire \(j\) and flips wire \(j+1\) if both controls are one. Thus, for \(y=\pref_v z\),
\begin{equation}\label{eq:forward-ladder}
  y_0=z_0,\qquad y_{j+1}=z_{j+1}\oplus v_j y_j
  \quad (0\le j<s-1).
\end{equation}
In the inverse ladder, the reverse order ensures that wires \(j\) and \(j+1\) still hold \(y_j\) and \(y_{j+1}\) when \(G_j\) acts. Hence
\begin{equation}\label{eq:inverse-ladder}
  (L_v y)_0=y_0,\qquad (L_v y)_{j+1}=y_{j+1}\oplus v_j y_j
  \quad (0\le j<s-1).
\end{equation}

\begin{lemma}[Toffoli ladders {\cite[Section~5.4]{nie}}]\label{lem:toffoli-ladder}
Suppose the controls \(v_j\) are on distinct wires outside the \(s\)-bit data register. Then \(\pref_v\) and \(L_v\) admit circuits with \(O(s)\) NCT gates, \(O(\log(s+1))\) depth, and no ancillas. Both circuits preserve all control wires.
\end{lemma}

\begin{figure}[htbp]
  \centering
  \includegraphics{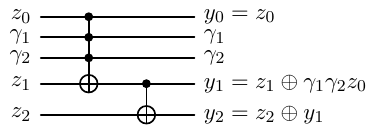}
  \caption{Logical circuit for a three-bit product-controlled ladder with \(v_0=\gamma_1\gamma_2\) and \(v_1=1\). The first gate flips \(z_1\) when \(z_0,\gamma_1,\gamma_2\) are all one. The second gate is a CNOT with the updated bit \(y_1\) as the control and \(z_2\) as the target. The inverse reverses the gate order.}
  \label{fig:product-ladder-target}
\end{figure}

In a product-controlled ladder, \(v_j\) is the product of \(d_j\) control bits. Step \(j\) flips the bit on data wire \(j+1\) if the bit on data wire \(j\) and all \(d_j\) control bits are one. It therefore acts as a \((d_j+1)\)-controlled NOT. When \(d_j=0\), the empty product is one and the step is a CNOT. Figure~\ref{fig:product-ladder-target} illustrates a ladder with \(d_0=2\) and \(d_1=0\).

\begin{lemma}[Product-controlled ladders]\label{lem:product-ladder}
Let \(s\ge1\) be the number of data bits. For each \(0\le j<s-1\), let \(v_j=\prod_{k=1}^{d_j}c_{j,k}\), with \(d_j\ge0\) and the empty product equal to 1. All factors are on distinct physical wires outside the data register, including factors for different steps. Write \(N=s+\sum_j d_j\). Both \(\pref_v\) and \(L_v\) have NCT implementations of size \(O(N)\) and depth \(O(\log(N+1))\) that preserve all control wires and borrow and restore at most
\[
  \sum_{j=0}^{s-2}\max(d_j-1,0)
\]
dirty ancillas.
\end{lemma}

\begin{proof}
We construct the forward ladder \(\pref_v\).

First suppose every step either has one control wire or is unconditional. Partition the data positions into blocks by placing a boundary wherever the update to the next position has a control wire. Compute the XOR prefixes within each block in parallel with the CNOT ladder of Lemma~\ref{lem:cnot-ladder}. Number the blocks from left to right, starting at 0. Let \(z_i^{\mathrm{end}}\) be the value now stored at the end of block \(i\), and let \(w_i\) be the control on the update into block \(i\) for \(i\ge1\). Apply the Toffoli ladder of Lemma~\ref{lem:toffoli-ladder} to the block ends to obtain
\[
  e_0=z_0^{\mathrm{end}},\qquad
  e_i=z_i^{\mathrm{end}}\oplus w_i e_{i-1}\quad(i\ge1).
\]
By Eq.~\eqref{eq:forward-ladder}, \(e_i\) is the desired final value at the end of block \(i\). Every other position in block \(i\ge1\) still needs the same incoming contribution \(w_i e_{i-1}\).

To apply this correction, choose one position in block \(i\) other than its end as a temporary target. Use Lemma~\ref{lem:fanout} to fan out that bit into the other non-end positions, XOR \(w_i e_{i-1}\) into it with one Toffoli gate, and repeat the fanout. Each recipient sees the old and new values of the temporary target, which differ by exactly \(w_i e_{i-1}\). A block with no such target requires no correction. The first block has no incoming contribution. The corrections run in parallel because their target sets are disjoint and the block ends serve only as controls in this round. The local prefixes, the ladder on block ends, and the corrections use \(O(s)\) gates and \(O(\log(s+1))\) depth in total, without extra wires.

\smallskip
\noindent\emph{Expanding one step.}
Consider a step with \(d\ge2\) control factors \(\gamma_1,\ldots,\gamma_d\), and write \(P=\prod_{k=1}^{d}\gamma_k\).
Let \(a'\) be the value on the left endpoint after the preceding ladder steps, and let \(z\) be the original bit on the right endpoint. The required update is \(z\gets z\oplus Pa'\).
Insert \(d-1\) dirty ancillas between these endpoints, with initial values \(h_1,\ldots,h_{d-1}\). The expanded chain has one control per step.
\[
  a'\xrightarrow{\gamma_1}h_1\xrightarrow{\gamma_2}\cdots
   \xrightarrow{\gamma_{d-1}}h_{d-1}\xrightarrow{\gamma_d}z .
\]
In a forward pass, \(a'\) contributes \(Pa'\) to the right endpoint because it passes through all \(d\) controls.
Each initial ancilla value \(h_i\) also contributes, passing through the controls \(\gamma_{i+1},\ldots,\gamma_d\).
The last step thus XORs \(Pa'\oplus\eta\) into the right endpoint, where
\begin{equation}\label{eq:ladder-dirty-contribution}
  \eta=\bigoplus_{i=1}^{d-1}
    \left(h_i\prod_{k=i+1}^{d}\gamma_k\right).
\end{equation}
The term \(\eta\) depends only on the initial ancilla values and the controls, so it can be XORed into the right endpoint before the chain is evaluated. Figure~\ref{fig:product-edge} illustrates the three rounds below for the first gate of Fig.~\ref{fig:product-ladder-target}, where \(d=2\), \(a'=z_0\), and \(\eta=\gamma_2h_1\).

\begin{figure}[htbp]
  \centering
  \includegraphics{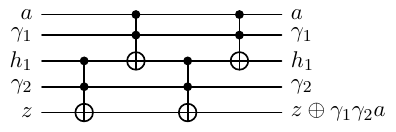}
  \caption{The three rounds for an update with two control factors. The first Toffoli XORs the initial contribution \(\gamma_2h_1\) into \(z\). The middle two Toffolis run the forward ladder and cancel that contribution. The final Toffoli restores \(h_1\).}
  \label{fig:product-edge}
\end{figure}

\smallskip
\noindent\emph{Three rounds for the full ladder.}
Expand every step with two or more control factors as above. Keep the steps with zero or one factor in place. Execute the following three rounds in order.
\begin{enumerate}
  \item \textbf{Insert the initial dirty contribution.}
  For each expanded step, run the forward ladder on its dirty ancillas alone. This collects the contributions from \(h_1,\ldots,h_{d-1}\) at the last ancilla. XOR its value into the right endpoint under control \(\gamma_d\), then reverse the local ladder on the ancillas. The right endpoint now holds \(z\oplus\eta\), and the ancillas again hold \(h_1,\ldots,h_{d-1}\).
  \item \textbf{Run the forward ladder on the entire expanded chain.}
  To track the output, read the updates in their defining forward order. When propagation reaches an expanded step, its left endpoint supplies its updated value \(a'\). The final Toffoli of this expanded step XORs \(Pa'\oplus\eta\) into its right endpoint, giving
  \[
    (z\oplus\eta)\oplus(Pa'\oplus\eta)=z\oplus Pa'.
  \]
  Starting from \(y_0=z_0\), each step therefore gives the required product-controlled update on the next original wire.
  \item \textbf{Restore the borrowed wires.}
  In round 2, the dirty ancillas of each expanded step were updated by the local forward ladder on the left endpoint and those ancillas. That ladder started from the values \((a',h_1,\ldots,h_{d-1})\). Apply its inverse to the same wires, stopping before the right endpoint. The inverse returns \((a',h_1,\ldots,h_{d-1})\), which restores the ancillas while preserving the computed outputs.
\end{enumerate}

In round 1, each local circuit uses its own right endpoint, dirty ancillas, and controls. Round 3 uses the left endpoints instead. Within each of these rounds, the circuits therefore act on disjoint sets of wires and run in parallel.
The expanded chain has at most \(N\) wires counting its original data wires and dirty ancillas. Round 2 is a single ladder on this chain. In rounds 1 and 3, the local ladders have total length \(O(N)\). The construction for zero or one control per step therefore gives \(O(N)\) gates and \(O(\log(N+1))\) depth for the three rounds combined.
Each expanded step uses \(d-1\) dirty ancillas, giving the stated space bound. Reversing the circuit implements \(L_v\) with the same resources.
\end{proof}

\section{A constant adder with one dirty ancilla}\label{sec:space}

Section~\ref{sec:passes} reduces constant addition to two segmented updates, Section~\ref{sec:segmented} gives a circuit for segmented addition, and Section~\ref{sec:two-halves} shows how one dirty ancilla suffices.

\subsection{Reducing constant addition to two segmented updates}\label{sec:passes}

Let \(x\) be the \(n\)-bit input and \(c\) the constant. Write \(\sigma=(x+c)\bmod 2^n\).
If \(r_i\) is the carry into position \(i\), the full-adder rule gives
\begin{equation}\label{eq:constant-carries}
  r_0=0,\qquad
  \sigma_i=x_i\oplus c_i\oplus r_i,\qquad
  r_{i+1}=
  \begin{cases}
    x_i r_i,&c_i=0,\\
    x_i\lor r_i,&c_i=1.
  \end{cases}
\end{equation}
We write the sum in two passes. In the first pass, we update the positions with \(c_i=0\), and in the second pass we update the positions with \(c_i=1\). In each pass, we list the target positions from least to most significant. A segment consists of consecutive entries in this list. Adjacent entries within a segment may be separated by a gap in the original register. The positions in each gap belong to the other pass, so their values remain fixed during the current update.

\paragraph{First pass.}
Consider the lowest group of consecutive zeros in \(c\). Every position below this group has \(c_i=1\). If any input bit below the group is one, it generates a carry that stays one until it reaches the group. Adding that incoming carry acts as an increment on the zero positions. If all lower input bits are zero, the incoming carry is zero.

Now consider two groups of zeros separated by ones in \(c\). An input one anywhere in the gap sends a carry of one into the higher group, starting a new increment. If all input bits in the gap are zero, the gap passes the carry from the lower group, so the two groups belong to the same segment.

\begin{figure}[htbp]
  \centering
  \includegraphics{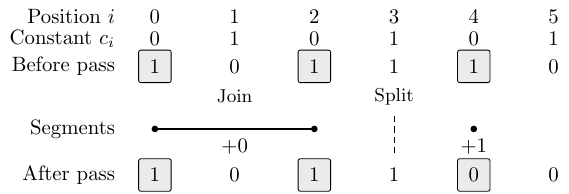}
  \caption{First pass for \(c=(101010)_2\) and \(x=(011101)_2\).
  Bits are shown from least to most significant, and boxes mark the targets.
  The gap bit \(x_1=0\) joins positions \(0\) and \(2\), while \(x_3=1\) starts a new segment at position \(4\).
  The circuit adds \(\alpha=0\) to the lowest segment and \(1\) to the other.}
  \label{fig:first-pass-example}
\end{figure}

The carry recurrence in Eq.~\eqref{eq:constant-carries} makes this description of the first pass precise. At a target position, \(\sigma_i=x_i\oplus r_i\) and \(r_{i+1}=x_i r_i\) are the bit rules for adding the incoming carry. Across a gap \(F\) of positions with \(c_i=1\), iterating \(r_{i+1}=x_i\lor r_i\) gives
\[
  r_{\mathrm{out}}=r_{\mathrm{in}}\lor\bigvee_{i\in F}x_i .
\]
Thus, if \(x_i=1\) anywhere in a gap, the next target position starts a new segment. Every segment after the first is incremented. If \(i_0\) is the least significant target position, the value added to the first segment is
\begin{equation}\label{eq:first-segment-increment}
  \alpha=\bigvee_{i<i_0} x_i,
\end{equation}
where the empty OR is zero. Thus this pass writes precisely the final sum bits at the zero positions of \(c\).
Figure~\ref{fig:first-pass-example} shows how the input gap bits determine the segments in a six-bit example.

\paragraph{Second pass.}
Consider a group of \(t\) consecutive ones in \(c\). As a \(t\)-bit integer, this group has value \(2^t-1\equiv -1\pmod{2^t}\). An incoming carry of zero therefore gives a decrement. An incoming carry of one makes the total addend \(2^t\), which is zero modulo \(2^t\). The lowest group of ones receives carry zero because all constant bits below it are zero.

Now consider two groups of ones separated by zeros in \(c\). The first pass has already written the sum bits in the gap. A sum bit of one means that the original input bit and the incoming carry differ, so their product, the outgoing carry, is zero. Since \(c_i=0\) throughout the rest of the gap, the carry stays zero and the higher group starts a new decrement. If all the sum bits in the gap are zero, the gap passes the incoming carry, so the two groups belong to the same segment.

\begin{figure}[htbp]
  \centering
  \includegraphics{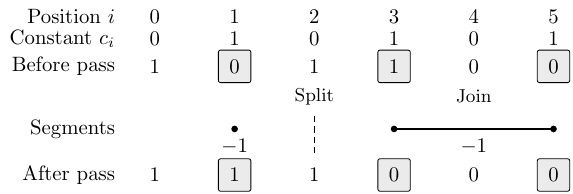}
  \caption{Second pass for the addition in Fig.~\ref{fig:first-pass-example}.
  The gaps now hold the sum bits written by the first pass. The value \(\sigma_2=1\) separates positions \(1\) and \(3\), while \(\sigma_4=0\) joins positions \(3\) and \(5\).
  Both segments are decremented, giving the final sum \((000111)_2\).}
  \label{fig:second-pass-example}
\end{figure}

At a gap position, \(c_i=0\), so Eq.~\eqref{eq:constant-carries} gives \(\sigma_i=x_i\oplus r_i\) and \(r_{i+1}=x_i r_i\).
If \(\sigma_i=1\), exactly one of \(x_i\) and \(r_i\) is one, so \(r_{i+1}=0\).
If \(\sigma_i=0\), then \(x_i=r_i\), so \(r_{i+1}=r_i\).
Applying the two cases across a gap \(F\) gives
\begin{equation}\label{eq:second-pass-gap-carry}
  r_{\mathrm{out}}=r_{\mathrm{in}}\prod_{i\in F}(1\oplus\sigma_i).
\end{equation}
Thus, if \(\sigma_i=1\) anywhere in a gap, the next target position starts a new segment.
Within a segment, every intervening gap passes the carry, so the target bits follow the same addition rule as consecutive ones in \(c\). Every segment starts with carry zero, so a segment with \(t\) target positions is decremented modulo \(2^t\). This writes the remaining sum bits. If a pass has no target positions, its action is the identity.
Figure~\ref{fig:second-pass-example} shows how the sum bits written in the first pass determine the segments in the second.

\begin{table}[htbp]
  \centering
  \begin{tabular}{l@{\qquad}cccccc}
    \toprule
    Original position \(i\) & 5 & 4 & 3 & 2 & 1 & 0 \\
    \midrule
    Constant \(c_i\) & 1 & 0 & 1 & 0 & 1 & 0 \\
    Input \(x_i\) & 0 & 1 & 1 & 1 & 0 & 1 \\
    After the first pass & 0 & \(\mathbf{0}\) & 1 & \(\mathbf{1}\) & 0 & \(\mathbf{1}\) \\
    After the second pass & \(\mathbf{0}\) & 0 & \(\mathbf{0}\) & 1 & \(\mathbf{1}\) & 1 \\
    \bottomrule
  \end{tabular}
  \caption{Adding \(c=(101010)_2\) to \(x=(011101)_2\). Bold entries mark the positions targeted in the corresponding pass.}
  \label{tab:two-pass-example}
\end{table}

In Table~\ref{tab:two-pass-example}, position 1 initially holds zero and connects positions 0 and 2. Position 3 initially holds one and separates positions 2 and 4. The first pass therefore partitions its targets into \((0,2)\mid(4)\), adds zero to the first segment, and increments the second. In the second pass, the new value at position 2 separates positions 1 and 3, while the new value at position 4 connects positions 3 and 5. The segments are \((1)\mid(3,5)\). Decrementing both gives \((000111)_2=(29+42)\bmod 64\).

\paragraph{Reduction to segmented addition.}
We decrement the segments with two segmented additions and increment them with two segmented subtractions.
For a pass with \(s\) targets, borrow an \(s\)-bit register \(A\) with arbitrary initial value \(a\). If a segment \(S\) has \(t\) target positions, let \(a_S\) be the value on the corresponding bits of \(A\). Then \(a_S\) and its bitwise complement \(\overline{a_S}\) satisfy
\[
  a_S+\overline{a_S}=2^t-1\equiv -1\pmod{2^t}.
\]

First add \(A\) to the targets within each segment, with a carry-in \(k\) for the lowest segment. Complement \(A\), add it again with zero carry-in, and complement it once more to restore its initial value. The circuit subtracts one from every segment and adds \(k\) to the lowest.

In the second pass we set \(k=0\). In the first pass we set \(k=1\oplus\alpha=\prod_{i<i_0}(1\oplus x_i)\) and reverse the circuit. The two additions become subtractions, giving an increment in every higher segment and an addition of \(1-k=\alpha\) in the lowest.

Within each pass, both calls use the same segment boundaries. Number the \(s\) targets by \(j=0,\ldots,s-1\) in increasing order, and let \(q_j=1\) when targets \(j\) and \(j+1\) belong to the same segment. If \(F_j\) is their intervening gap and \(z_i\) is the bit currently stored at position \(i\), then
\begin{equation}\label{eq:gap-controls}
  q_j=\prod_{i\in F_j}(1\oplus z_i).
\end{equation}
The gap sets are determined at circuit synthesis time, and the gap values can be in superposition. The segment boundaries and the carry-in depend only on positions held fixed during the pass. Section~\ref{sec:segmented} implements segmented addition coherently with these controls.

\subsection{Coherent segmented addition}\label{sec:segmented}

We implement segmented addition on \(s\)-bit registers \(A\) and \(B\) using product-controlled ladders. Here \(s\ge1\), and \(A\) and \(B\) initially hold the addend \(a\) and the target value \(y\), respectively. A control \(q_j=1\) puts positions \(j\) and \(j+1\) in the same segment. The circuit preserves \(A\) and adds \(a_S\) to \(y_S\) modulo \(2^{|S|}\) in each segment \(S\), with an extra carry-in \(k\) for the lowest segment.

\begin{lemma}[Segmented addition]\label{lem:segmented-addition}
Suppose \(q_j\) is a product of \(f_j\) factors, each a control bit or its complement. Let \(k\) be a constant bit or a product of \(d\) such factors, with \(d=0\) for constant \(k\). The factors across all products use distinct physical wires outside \(A\) and \(B\), and an empty product equals one. With \(K=\sum_{j=0}^{s-2} f_j\) and \(M=s+K+d\), segmented addition and its inverse admit NCT circuits of size \(O(M)\) and depth \(O(\log(M+1))\). They preserve every control wire and use at most \(K\) dirty wires besides the input registers and the control wires.
\end{lemma}

\begin{proof}
Table~\ref{tab:segmented-addition} gives the seven register updates of the circuit in Fig.~\ref{fig:segmented-addition}. The construction extends the ladder-to-adder reduction of Nie et al.~\cite[Eq.~(5)]{nie} by resetting the carry at each segment boundary.

Let \(\rho_j\) be the carry into position \(j\), and let \(p_j=a_j\oplus y_j\). The desired sum bit is \(p_j\oplus\rho_j\). The usual carry out of position \(j\) is \(a_j y_j\oplus p_j\rho_j\), and \(q_j\) determines whether it enters position \(j+1\). Thus
\[
  \rho_0=k,\qquad
  \rho_{j+1}=q_j\bigl(a_j y_j\oplus p_j\rho_j\bigr).
\]
We store the carry in \(A\) by encoding it as \(u_j=a_j\oplus\rho_j\). Since \(a_j y_j=(1\oplus p_j)a_j\), the carry recurrence becomes \(\rho_{j+1}=q_j(a_j\oplus p_j u_j)\). Taking the XOR with \(a_{j+1}\) gives
\begin{equation}\label{eq:segmented-carry}
  u_0=a_0\oplus k,\qquad
  u_{j+1}=a_{j+1}\oplus q_j a_j\oplus q_j p_j u_j .
\end{equation}
Let \(e_0=(1,0,\ldots,0)\) and set \(d_{\!A}=L_q a\oplus k e_0\). By Eq.~\eqref{eq:inverse-ladder}, \((d_{\!A})_0=a_0\oplus k\) and \((d_{\!A})_{j+1}=a_{j+1}\oplus q_j a_j\). These are the input terms of the forward ladder in Eq.~\eqref{eq:forward-ladder}, so Eq.~\eqref{eq:segmented-carry} gives \(u=\pref_{qp}d_{\!A}\). Products in ladder subscripts are entrywise, so \(qB\) denotes the controls \(q_j B_j\) for \(0\le j<s-1\).

\begin{table}[htbp]
  \centering
  \begin{tabular}{@{}clll@{}}
    \toprule
    Step & Register update & Resulting \(A\) & Resulting \(B\) \\
    \midrule
    1 & \(B\gets B\oplus A\)                  & \(a\) & \(p\) \\
    2 & \(A\gets L_q A\oplus k e_0\)         & \(d_{\!A}\) & \(p\) \\
    3 & \(A\gets\pref_{qB} A\)              & \(u\) & \(p\) \\
    4 & \(B\gets B\oplus A\)                  & \(u\) & \(w=p\oplus u\) \\
    5 & \(A\gets L_{q\overline B} A\)        & \(d_{\!A}\) & \(w\) \\
    6 & \(A\gets\pref_q(A\oplus k e_0)\)     & \(a\) & \(w\) \\
    7 & \(B\gets B\oplus A\)                  & \(a\) & \(p\oplus\rho\) \\
    \bottomrule
  \end{tabular}
  \caption{Segmented addition with initial register values \(A=a\) and \(B=y\). Each update uses the register values at the start of its step.}
  \label{tab:segmented-addition}
\end{table}

\begin{figure}[htbp]
  \centering
  \includegraphics{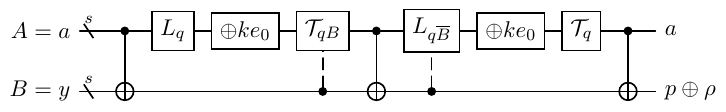}
  \caption{Circuit for the seven updates in Table~\ref{tab:segmented-addition}. Targets on \(B\) denote bitwise CNOT layers from \(A\) to \(B\). The dashed lines show which ladders use the bits currently stored in \(B\) as controls.}
  \label{fig:segmented-addition}
\end{figure}

In Table~\ref{tab:segmented-addition}, step 1 writes \(p=y\oplus a\) into \(B\), and step 2 prepares \(d_{\!A}\) in \(A\). Step 3 uses the current contents \(B=p\), so its ladder is \(\pref_{qp}\) and leaves \(A=u\).

Step 4 writes \(w=p\oplus u\) into \(B\). The inverse of step 3 is \(L_{qp}\), which sends \(u\) back to \(d_{\!A}\). Step 5 uses \(L_{q\overline w}\) with the current contents \(B=w\). The two ladders have the same action on \(u\) because
\[
  (1\oplus w_j)u_j=(1\oplus p_j\oplus u_j)u_j=p_j u_j.
\]
In particular, Eq.~\eqref{eq:inverse-ladder} gives
\[
  (L_{q\overline w}u)_{j+1}
  =u_{j+1}\oplus q_j(1\oplus w_j)u_j
  =u_{j+1}\oplus q_jp_j u_j
  =(d_{\!A})_{j+1}.
\]
The lowest bit remains \(u_0=(d_{\!A})_0\), so step 5 restores \(A\) to \(d_{\!A}\). Step 6 cancels \(k e_0\), leaving \(L_q a\), and then applies \(\pref_q\) to recover \(a\). Finally, step 7 writes \(w\oplus a=p\oplus\rho\) into \(B\), using \(u=a\oplus\rho\).

The four ladder calls in Table~\ref{tab:segmented-addition} all act on \(A\). The controls in \(L_q\) and \(\pref_q\) have \(f_j\) factors at position \(j\). The other two ladders have \(f_j+1\), with the additional factor on \(B_j\). Different steps use different wires of \(B\). The factors in the \(q_j\) use disjoint wires outside both registers. Lemma~\ref{lem:product-ladder} therefore applies to each ladder. At position \(j\), it uses at most \(\max(f_j-1,0)\) borrowed wires with \(f_j\) factors and \(f_j\) with \(f_j+1\) factors. Thus a pool of \(K=\sum_j f_j\) dirty wires suffices for all four calls, since each call restores its workspace. The parameter \(N\) in Lemma~\ref{lem:product-ladder} is \(s+K\) for \(L_q\) and \(\pref_q\), and \(s+K+(s-1)=2s+K-1\) for \(\pref_{qB}\) and \(L_{q\overline B}\). Thus each call uses \(O(s+K)\) gates and \(O(\log(s+K+1))\) depth.

The carry-in XORs in steps 2 and 6 target \(A_0\). For a product of \(d\) factors, Lemma~\ref{lem:multi-controlled-not} implements each XOR with \(O(d)\) gates and \(O(\log(d+1))\) depth. It can borrow and restore \(B_0\), which is outside the carry-in controls. For a constant \(k\), each XOR uses at most one \(X\) gate. Complemented controls require two layers of \(X\) gates, one before and one after the relevant operation. The XORs in steps 1, 4, and 7 each use a layer of \(s\) parallel CNOT gates.

Combining these costs gives \(O(M)\) gates, \(O(\log(M+1))\) depth, and at most \(K\) extra dirty wires. All steps are exact basis permutations, and the calculation preserves the controls and restores the borrowed wires on every basis input. By linearity the circuit acts as required on arbitrary quantum states. Reversing it gives segmented subtraction with the same resource bounds.
\end{proof}

\subsection{Reducing the workspace to one dirty ancilla}\label{sec:two-halves}

In Lemma~\ref{lem:two-pass-adder}, we construct a constant adder using at most \(n\) dirty ancillas. In Theorem~\ref{thm:constant}, we reduce this number to one.

\begin{lemma}[Two-pass constant addition]\label{lem:two-pass-adder}
For every \(n\ge1\) and \(c\in\{0,\ldots,2^n-1\}\), the two passes of Section~\ref{sec:passes} give an exact NCT circuit for \(U_c\) with \(O(n)\) gates, \(O(\log(n+1))\) depth, and at most \(n\) dirty ancillas.
\end{lemma}

\begin{proof}
In a nonempty pass with \(s\) target positions, the addend register \(A\) uses \(s\) dirty ancillas. If gap \(j\) contains \(f_j\) bits, Eq.~\eqref{eq:gap-controls} gives \(f_j\) factors for \(q_j\). The gaps are disjoint and lie outside the target positions, so \(K=\sum_j f_j\le n-s\). By Lemma~\ref{lem:segmented-addition}, \(K\) further dirty ancillas suffice for the ladder calls. The carry-in XOR can borrow \(B_0\) from the target positions. The total number of dirty ancillas outside the input register is therefore at most
\[
  s+K\le n .
\]
Both the addend and the ladder workspace are restored at the end of each pass, so the two passes can share the same \(n\) dirty ancillas.

The \(d\) control bits for the carry-in lie below the first target and are disjoint from the targets and the gaps between them. Thus \(M=s+K+d\le n\). Each pass uses two calls to the segmented adder or its inverse and two layers of \(X\) gates on \(A\). The resulting constant adder uses \(O(n)\) gates and \(O(\log(n+1))\) depth.
\end{proof}

We follow H\"aner et al.~\cite[Fig.~5]{haner} in dividing the register into two halves to reduce the number of dirty ancillas, as shown in Fig.~\ref{fig:one-dirty-adder}.

\begin{restatedconstanttheorem}[Constant addition, restated]
For every \(n\ge 1\) and \(c\in\{0,\ldots,2^n-1\}\), there is an exact NCT circuit for \(U_c\otimes I\) on \(n+1\) qubits with all-to-all connectivity. It uses \(O(n)\) gates and has depth \(O(\log(n+1))\). The identity acts on the single dirty ancilla.
\end{restatedconstanttheorem}

\begin{proof}
For \(n=1\), addition is either \(X\) or the identity. For \(n\ge2\), take \(\ell=\lfloor n/2\rfloor\) and \(h=n-\ell\), and write
\[
  x=L+2^\ell H,\qquad c=c_L+2^\ell c_H,
  \qquad 0\le L,c_L<2^\ell,\quad 0\le H,c_H<2^h .
\]
Let \(f\) be the external dirty ancilla and \(r=[L\ge2^\ell-c_L]\) the carry out of \(L+c_L\). Figure~\ref{fig:one-dirty-adder} implements the following updates in order. Updates to \(L\) are modulo \(2^\ell\), and updates to \(H\) are modulo \(2^h\).
\begin{equation}\label{eq:half-schedule}
  H\gets H+r,\qquad
  L\gets L+c_L,\qquad
  H\gets H+c_H.
\end{equation}

\begin{figure}[htbp]
  \centering
  \includegraphics{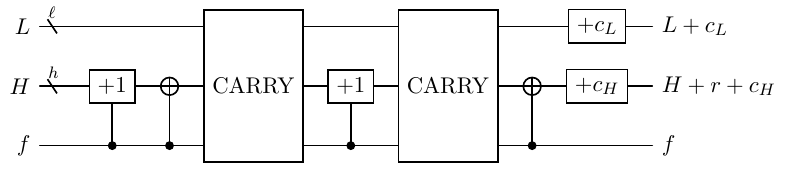}
  \caption{Constant addition with one dirty ancilla, adapted from H\"aner et al.~\cite[Fig.~5]{haner}. Each \(\mathrm{CARRY}\) box XORs the carry \(r\) from the lower half into \(f\), and the targets on \(H\) denote bitwise fanout from \(f\). The final additions \(+c_L\) and \(+c_H\) are executed in sequence to reuse workspace.}
  \label{fig:one-dirty-adder}
\end{figure}

When \(c_L=0\), we omit the carry correction. Otherwise, the correction in Fig.~\ref{fig:one-dirty-adder} adds \(r\) to \(H\), preserves \(L\), and restores \(f\). Each \(\mathrm{CARRY}\) gate compares \(L\) with \(2^\ell-c_L\), borrowing a wire from \(H\). Each controlled \(+1\) borrows a wire from \(L\), and the two fanouts give the controlled bitwise complements. Lemmas~\ref{lem:fanout}, \ref{lem:constant-comparator}, and~\ref{lem:controlled-increment} bound the correction by \(O(n)\) gates and \(O(\log(n+1))\) depth.

The two constant additions use Lemma~\ref{lem:two-pass-adder}. The addition on \(L\) needs at most \(\ell\) dirty ancillas, and \(H\) together with \(f\) provides \(h+1\ge\ell\) available wires. The addition on \(H\) needs at most \(h\) dirty ancillas, and \(L\) together with \(f\) provides \(\ell+1\ge h\) wires. Each addition restores its borrowed wires before the next operation.

The carry correction and the two additions together use \(O(n)\) gates and have depth \(O(\log(n+1))\). The outputs are \((L+c_L)\bmod 2^\ell\) and \((H+c_H+r)\bmod 2^h\), with the external qubit \(f\) restored.
\end{proof}

\section{Conclusion}

We have constructed an exact in-place circuit for adding a classical constant modulo \(2^n\) with \(O(n)\) NCT gates, \(O(\log(n+1))\) depth under all-to-all connectivity, and one dirty ancilla. The two passes express constant addition as increments and decrements on segments whose boundaries depend on the current register values. Product-controlled ladders implement these updates coherently, and each half of the register supplies temporary workspace for the other.

The lower bounds in Section~\ref{sec:intro} show that the gate count, depth, and ancillary space are all optimal in the worst case over constants.

\section*{AI statement}
We used GPT-6.2 to discuss and verify the ideas presented in this paper and to assist in drafting the manuscript. We take full responsibility for the correctness of the results and the content of the paper.

\bibliographystyle{unsrt}
\bibliography{references}
\end{document}